\documentclass[10pt,twocolumn,twoside]{IEEEtran}

\usepackage{amsmath,amssymb,amsthm}
\usepackage{graphicx,booktabs,array,cite,url,placeins}
\usepackage[hidelinks]{hyperref}
\hypersetup{pdftitle={Minimum-Displacement Safe Admission to Open Formations Under Fixed Deadlines}}
\newtheorem{theorem}{Theorem}
\newtheorem{lemma}{Lemma}
\newtheorem{proposition}{Proposition}
\newtheorem{corollary}{Corollary}
\theoremstyle{definition}

\theoremstyle{remark}

\newcommand{\R}{\mathbb{R}}
\newcommand{\pos}[1]{\left(#1\right)_+}
\newcommand{\norm}[1]{\left\lVert#1\right\rVert}

\begin{document}
\title{Minimum-Displacement Safe Admission to Open Formations Under Fixed Deadlines}
\author{Heng~Shi$^{1}$, Tianyu~Gao$^{2}$, Longjie~Gao$^{2}$, Minchi~Kuang$^{1,*}$, and Jihong~Zhu$^{1,*}$%
\thanks{$^{1}$Department of Precision Instruments, Tsinghua University, Beijing 100084, China (e-mail: shiheng@tsinghua.edu.cn).}%
\thanks{$^{2}$School of Computer Science and Technology, Xinjiang University, Urumqi 830046, China.}%
\thanks{$^{*}$Corresponding authors: Minchi Kuang (kuangmc@tsinghua.edu.cn) and Jihong Zhu (jhzhu@tsinghua.edu.cn).}%
\thanks{The supplementary video illustrates the ordered-chain maneuver and the seven-quadrotor runs in Table~\ref{tab:quad}. The video and supporting data are available at \mbox{\url{https://shiheng.site/open-formation/}}.}}
\maketitle

\begin{abstract}
We derive the minimum peak displacement of each incumbent when a newcomer joins an ordered chain of double integrators under fixed return deadlines. Incumbents start at rest with uniform acceleration bounds and sufficient speed limits. The target lies at or beyond both the full-braking stop and the nearest admissible slot. Each incumbent's minimum peak displacement equals the positive part of the braking distance left uncovered by the front clearance and intervening spacing slack. A single pass along the chain gives these minima, and one maneuver attains them simultaneously under necessary and sufficient deadline conditions. For agents already in motion, we give necessary tests based on terminal states and separation along paths, and plan piecewise-constant controls in fixed corridors. On 18 initial admissions constructed from NTU VIRAL data, minimizing peak displacement reduced the episode peak by a median of 75.0\% relative to minimizing control effort. On 21 recovery tasks with shared histories, the two objectives gave identical episode peaks. Post-event peaks fell on 11 tasks and tied on ten, while mean control effort rose from 4.32 to 7.11~m$^2$/s$^3$. In six offline seven-quadrotor runs, peak minimization reduced post-entry peaks at higher effort. Replanning from matched states gave tied planned peaks in ten of twelve cases. In wind, the effort-regularized planner avoided thrust clipping with a prescribed $250$~ms activation delay. Both replans took less than $250$~ms in the original run and longer on replay.
\end{abstract}


\section{Introduction}
\label{sec:intro}
\IEEEPARstart{A}{ newcomer} approaching a stationary line of vehicles may need more space to stop than the front gap provides. To admit the newcomer, the lead vehicle must then yield. How far back does this requirement propagate? Even if we know each vehicle's smallest peak over all feasible joint maneuvers, the maneuvers that realize these minima could demand incompatible motions from a shared neighbor.

If five agents must recover by $3$~s and two newcomers arrive at $1$ and $1.8$~s, the second arrival leaves only $1.2$~s for the original five. Their largest deviations may already lie in the past. Two continuations can thus have identical episode peaks even when one requires substantially less motion after the event.

\subsection{Related Work}
Information isolation limits the propagation of tracking errors in open formations~\cite{base2026}. A separate physical question is how much space braking requires. Platoon controllers can create a gap within a time window~\cite{scholte2020}. Chavez Armijos et al.~\cite{chavez2023} optimize maneuver time and aggregate terminal position and speed penalties subject to a time limit. Merging can also allow flexible ordering~\cite{hu2025}. Chalaki et al.~\cite{chalaki2023} use reachable terminal states to minimize aggregate disruption and allow time relaxation. Here the order and individual deadlines are fixed. Even a vehicle that returns exactly to its prescribed state can incur a large intermediate displacement.

Reciprocal avoidance~\cite{orca2011} and barrier certificates~\cite{cbf2017,wang2017} enforce local safety. Terminal constraints in model predictive control (MPC)~\cite{mayne2000} and backup trajectories in safety filters~\cite{wabersich2021} address future feasibility. IMPC-DR uses buffered Voronoi constraints and deadlock resolution~\cite{impcdr}. Plug-and-play MPC can adjust terminal equilibria when membership changes~\cite{bodmer2026}. We retain the existing terminal states and deadlines.

Bounded-acceleration planning and integrator reach sets are well studied~\cite{johnson2012,haddad2023}. Nguyen and Au~\cite{nguyen2019} give a closed-form test for a single vehicle's arrival time and velocity. We use the corresponding endpoint geometry to couple adjacent agents. Interval polynomial nonnegativity~\cite{henrion2006} lets us enforce separation between knots. Fixing the corridors and durations avoids the nonlinear or biconvex subproblems encountered in broader trajectory formulations~\cite{elango2025,marcucci2025}, at the cost of restricting admissible motion.

\subsection{Displacement Bounds and Joint Attainment}
Theorem~\ref{thm:chain} gives the componentwise minimum for a chain initially at rest. Each member passes the remaining braking demand to its neighbor. A common return map preserves spacing even when members return at different times.

Summing separation constraints along a path also gives displacement bounds for moving formations. Joint terminal information can tighten these bounds. For scalar intervals on a directed acyclic graph (DAG), the path test is exact at a fixed time. When edge directions differ, the centralized planner minimizes the largest incumbent displacement.
\section{Fixed Commitments and Displacement}
\label{sec:problem}
\subsection{Dynamics and Terminal Conditions}
At arrival $e$, all measured states are fixed. Until $H$, each agent in the finite roster follows
\begin{equation}
 \dot p_i=v_i,\quad \dot v_i=u_i,\quad
 \norm{u_i}_\infty\le a_i,\quad\norm{v_i}_\infty\le\bar v_i.
 \label{eq:dyn}
\end{equation}
Positions lie in $\R^d$. Inputs are measurable and $a_i>0$ bounds each component almost everywhere. Every accepted member retains an affine reference $\rho_i(t)$, an absolute deadline $D_i\le H$, a target $(g_i,w_i)$, and nonnegative tolerances $(\epsilon_{p,i},\epsilon_{v,i})$. Put $c_i(t)=g_i+(t-D_i)w_i$. Write $\mathcal C_i$ for the conditions on $[\max\{e,D_i\},H]$ given by
\begin{equation}
 \norm{p_i(t)-c_i(t)}_\infty\le\epsilon_{p,i},\quad
 \norm{v_i(t)-w_i}_\infty\le\epsilon_{v,i}.
 \label{eq:terminal}
\end{equation}
Zero tolerances enforce the exact terminal state and its continuation. Positive tolerances permit deviations even at the deadline. If $D_i<e$, the verified prefix must already have satisfied the elapsed part of the commitment.

Each active pair has a fixed unit separating normal $n_{ij}$ and a required center distance $r_{ij}>0$. The corridor
\begin{equation}
 n_{ij}^{\top}(p_j(t)-p_i(t))\ge r_{ij},\qquad e\le t\le H
 \label{eq:corridor}
\end{equation}
implies Euclidean separation by Cauchy--Schwarz. On a line, adjacent gaps suffice. In the flight-derived and planar tasks we fix $n_{ij}=(p_j-p_i)/\|p_j-p_i\|_2$ when the edge first appears. Section~VI-A specifies the spatial cases. Changing normals may restore feasibility.

\subsection{What an Admission Can Change}
For a fixed nonempty protected set $\mathcal I$ of incumbents, let $B_e^{\rm hist}$ be the maximum reference deviation already incurred, including the event state. Define
\begin{align}
 B_e^{\rm tail}&=\max_{i\in\mathcal I}\sup_{e\le t\le H}
       \norm{p_i(t)-\rho_i(t)}_\infty,\label{eq:tail}\\
 B_e^{\rm episode}&=\max\{B_e^{\rm hist},B_e^{\rm tail}\},\qquad
 \Delta B_e=(B_e^{\rm tail}-B_e^{\rm hist})_+ .\label{eq:episode}
\end{align}
Here $(z)_+=\max\{0,z\}$. The increment $\Delta B_e$ is the amount by which the continuation raises the record. It can vanish even when a maneuver is required. Attributing a change in $\Delta B_e$ or $B_e^{\rm tail}$ to entry requires a comparison with the same formation continuing without the entrant. With the event state fixed we solve
\begin{equation}
 \begin{aligned}
 \min_{u,B}\quad&B\\
 \text{subject to}\quad&\eqref{eq:dyn},\ \eqref{eq:corridor},\ \mathcal C_i
                      \text{ for all active agents},\\
 &B_e^{\rm tail}\le B .
 \end{aligned}
 \label{eq:minpeak}
\end{equation}
Newcomers outside $\mathcal I$ still satisfy their safety and terminal constraints. A tail budget adds $B\le\bar B$. An episode budget also requires $B_e^{\rm hist}\le\bar B$ before solving. Minimizing the tail minimizes the episode peak for the given prefix, but equal episode peaks can hide different continuations.
\section{Joint Attainment in Ordered Chains}
\label{sec:chain}

\subsection{Endpoint Moments}

Consider a scalar double integrator $\ddot p=u$ over duration $h>0$ with measurable input $|u(t)|\le a$. For endpoints $(p_0,v_0)$ and $(p_1,v_1)$ define
\begin{equation}
 w=v_1-v_0,\qquad
 z=p_1-p_0-\frac{h}{2}(v_0+v_1).
 \label{eq:moments}
\end{equation}

\begin{lemma}[Endpoint lens~\cite{johnson2012,haddad2023,nguyen2019}]
Two endpoint states $(p_0,v_0)$ and $(p_1,v_1)$ can be connected over duration $h>0$ by a measurable input satisfying $|u(t)|\le a$ if and only if $(w,z)$ satisfies
\begin{equation}
 |w|\le ah,\qquad
 |z|\le\frac{ah^2}{4}-\frac{w^2}{4a}.
 \label{eq:lens}
\end{equation}
Furthermore, every pair satisfying \eqref{eq:lens} admits an explicit realization with at most three nonempty constant-control intervals.
\label{lem:lens}
\end{lemma}

The construction is given in Appendix~\ref{app:lens}.

Applying \eqref{eq:lens} coordinatewise describes endpoint reachability under box input limits via the equivalent convex quadratic inequalities
\begin{equation}
 w^2+4az\le a^2h^2,\qquad w^2-4az\le a^2h^2.
 \label{eq:lenscone}
\end{equation}
Continuous path safety and velocity bounds are enforced separately.

\begin{figure*}[t]
 \centering
 \includegraphics[width=0.90\textwidth]{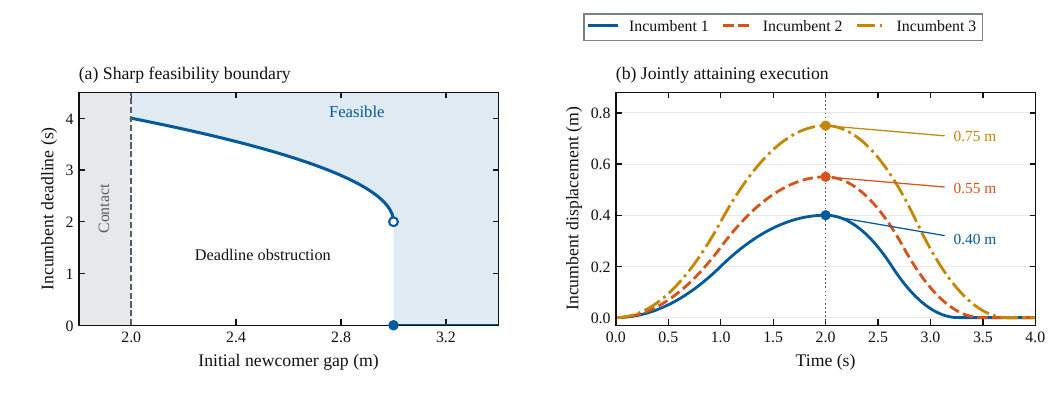}
 \caption{Ordered chain. (a) One incumbent at $x_1=0$, $a=1$~m/s$^2$, $v=2$~m/s, $r=1$~m, $D_J=4$~s and $g_J=d-1$~m. Thus $\ell=d-2$~m and \eqref{eq:goalregime} requires $d\ge2$~m. Circles at $d=3$~m mark the deadline jump. (b) For $x=[0,1.15,2.35]$~m, $d=2.25$~m, goal $x_m+r$ and $4$~s deadlines, one maneuver attains $[0.40,0.55,0.75]$~m.}
 \label{fig:chain}
\end{figure*}

\subsection{Necessary Displacement and Deadlines}

Let $x_1<\cdots<x_m$ be the stationary references of $m$ incumbents. A newcomer $J$ approaches from the right. At the event, set
\begin{equation}
 \begin{aligned}
  p_i(0)&=x_i, & \dot p_i(0)&=0, && i=1,\ldots,m,\\
  p_J(0)&=x_m+d, & \dot p_J(0)&=-v, && v>0.
 \end{aligned}
\end{equation}
Every agent obeys $|u_i(t)|\le a$ ($a>0$), and adjacent agents must preserve their order and minimum separation $r>0$ at all times. Incumbent $i$ must return to $(x_i,0)$ by its original deadline $D_i\ge 0$ and remain stationary for $t\ge D_i$. Newcomer $J$ must reach $(x_m+r+\ell,0)$ by deadline $D_J$ and hold that slot thereafter. No additional static obstacles or coupled input constraints are imposed.

The braking time $b$, local spacing slacks $s_i$, cumulative slacks $S_i$, braking excess $\delta$ and displacement bounds $\eta_i$ are given by
\begin{equation}
 \begin{aligned}
 b&=v/a,& s_i&=x_{i+1}-x_i-r\ge 0,\\
 S_i&=\sum_{j=i}^{m-1}s_j,& S_m&=0,\\
 \delta&=\frac{v^2}{2a}-(d-r),& \eta_i&=\pos{\delta-S_i}.
 \end{aligned}
 \label{eq:eta}
\end{equation}
The front clearance absorbs $d-r$ of the stopping distance. The intervening gaps absorb up to $S_i$ more. We assume
\begin{equation}
 \ell\ge\max\{0,-\delta\},\qquad \gamma=\delta+\ell\ge 0,
 \label{eq:goalregime}
\end{equation}
which includes the tight slot exactly $r$ ahead of the front incumbent ($\ell=0$) whenever $\delta\ge 0$. Denote the peak displacement of incumbent $i$ by $M_i=\sup_{t\ge 0}|p_i(t)-x_i|$.

Writing $\mathcal F$ for the feasible controls, we seek $u^\star\in\mathcal F$ such that
\[
 M_i(u^\star)=\inf_{u\in\mathcal F} M_i(u)
 \quad\text{for every }i=1,\ldots,m.
\]
Figure~\ref{fig:chain} illustrates the deadline threshold and joint attainment.

\newpage
\begin{theorem}[Simultaneous attainment]
Under the ordered-chain model with \eqref{eq:eta} and \eqref{eq:goalregime}, assume every agent's velocity limit is at least $\max\{v,\sqrt{a\gamma}\}$. A jointly safe execution satisfying all original return-and-hold commitments exists if and only if
\begin{align}
 \delta&\le\frac{v^2}{4a},\label{eq:braking}\\
 D_J&\ge b+2\sqrt{\gamma/a},\label{eq:newdeadline}\\
 D_i&\ge b+2\sqrt{\eta_i/a}\quad\text{for all } i \text{ with } \eta_i>0.\label{eq:olddeadline}
\end{align}
Every feasible execution satisfies $M_i\ge\eta_i$. Under \eqref{eq:braking}--\eqref{eq:olddeadline}, one control attains all minima simultaneously, leaving members with $\eta_i=0$ stationary. Individual budgets therefore add exactly the tests $B_i\ge\eta_i$.
\label{thm:chain}
\end{theorem}

\begin{proof}
\emph{Braking and displacement.}
Let $g(t)=p_J(t)-p_m(t)-r$ be the front clearance. Since $g'(0)=-v$ and $g''(t)\le 2a$ almost everywhere, integrating twice gives $g(t)\le d-r-vt+at^2$. Evaluating $g(b/2)\ge 0$ yields \eqref{eq:braking}. Independently, the newcomer's forward envelope satisfies
\begin{equation}
 p_J(t)\le x_m+d-vt+\tfrac{1}{2}at^2.
 \label{eq:newforward}
\end{equation}
Summing adjacent separation constraints gives $p_J(t)-p_i(t)\ge(m-i+1)r$. Using $x_m-x_i=(m-i)r+S_i$ and evaluating \eqref{eq:newforward} at $t=b$ gives
\begin{equation}
 p_i(b)\le x_i-(\delta-S_i).
 \label{eq:forcedshift}
\end{equation}
Since $M_i\ge 0$, every admissible measurable control must satisfy $M_i\ge\pos{\delta-S_i}=\eta_i$, regardless of switching structure.

\emph{Deadlines.}
If $\eta_i>0$ and $D_i\le b$, the post-deadline hold condition forces $p_i(b)=x_i$, contradicting \eqref{eq:forcedshift}. Thus $D_i>b$. Integrating backward from $(x_i,0)$ over $[0,D_i]$ yields $p_i(t)\ge x_i-\tfrac{1}{2}a(D_i-t)^2$. Combining this with \eqref{eq:newforward} bounds the clearance across the chain by $-\eta_i+a[(t-b)^2+(D_i-t)^2]/2$. Its minimum occurs at $t_*=(b+D_i)/2$, giving
\begin{equation}
 p_J(t_*)-p_i(t_*)-(m-i+1)r\le\frac{a}{4}(D_i-b)^2-\eta_i.
 \label{eq:deadlinewitness}
\end{equation}
The left side is nonnegative, so $D_i-b\ge 2\sqrt{\eta_i/a}$ irrespective of the displacement budget.

For the newcomer, $T=D_J\ge b$ follows from the speed change. The net displacement is $\gamma-ab^2/2$, hence $w=ab$ and $z=\gamma+ab(T-b)/2\ge 0$ in \eqref{eq:moments}. By \eqref{eq:lens},
\[
 \gamma\le \tfrac a4(T^2-b^2)-\tfrac{ab}{2}(T-b)
          =\tfrac a4(T-b)^2 .
\]
Taking the nonnegative root yields $D_J\ge b+2\sqrt{\gamma/a}$.

\emph{Joint construction.}
For each incumbent with $\eta_i>0$, set $\alpha_i=4\eta_i/b^2$ and $\tau_i=\sqrt{\eta_i/a}$, and apply the four-stage piecewise-constant control
\begin{equation}
 u_i(t)=
 \begin{cases}
 -\alpha_i,& 0\le t<b/2,\\
 \alpha_i,& b/2\le t<b,\\
 a,& b\le t<b+\tau_i,\\
 -a,& b+\tau_i\le t<b+2\tau_i,\\
 0,& t\ge b+2\tau_i,
 \end{cases}
 \label{eq:attaincontrol}
\end{equation}
and set $u_i(t)\equiv 0$ whenever $\eta_i=0$. For a moving incumbent $\eta_i\le\delta\le v^2/(4a)$, hence $\alpha_i\le a$. The first two segments steer incumbent $i$ to $(x_i-\eta_i,0)$ at $t=b$, and the next two return it to $(x_i,0)$ at $b+2\sqrt{\eta_i/a}\le D_i$ and hold it there, keeping $p_i(t)\in[x_i-\eta_i,x_i]$ so $M_i=\eta_i$. Newcomer $J$ applies $+a$ on $[0,b+\sqrt{\gamma/a})$, $-a$ on $[b+\sqrt{\gamma/a},b+2\sqrt{\gamma/a})$, and $0$ thereafter, reaching $(x_m+r-\delta,0)$ at $t=b$ and completing a rest-to-rest shift of length $\gamma$ to its goal by $D_J$. The newcomer's velocity stays in $[-v,\sqrt{a\gamma}]$ and each yielding incumbent's velocity lies in $[-v/2,\sqrt{a\eta_i}]$ with $\eta_i\le\gamma$.

To verify inter-incumbent safety, let $q_i(t)=x_i-p_i(t)$. On $[0,b]$, $q_i(t)=\eta_i G(t/b)$, where $G(x)=2x^2$ on $[0,\tfrac{1}{2}]$ and $G(x)=1-2(1-x)^2$ on $[\tfrac{1}{2},1]$. Since $S_i=S_{i+1}+s_i$, the arguments of the positive part differ by $s_i\ge0$. Monotonicity and the $1$-Lipschitz property give
\begin{equation}
 0\le\eta_{i+1}-\eta_i\le s_i.
 \label{eq:slack}
\end{equation}
Because $0\le G\le 1$, $q_{i+1}(t)-q_i(t)\le s_i$ holds on $[0,b]$, so $p_{i+1}(t)-p_i(t)\ge r$. For $t=b+s$, $s\ge0$, set $q_i(b+s)=Q_{\eta_i}(s)$. Write $T_\eta=\sqrt{\eta/a}$, with $Q_0\equiv0$. For $\eta>0$,
\begin{equation}
 Q_\eta(s)=
 \begin{cases}
 \eta-as^2/2, &0\le s<T_\eta,\\
 a(2T_\eta-s)^2/2, &T_\eta\le s<2T_\eta,\\
 0, &s\ge 2T_\eta .
 \end{cases}
 \label{eq:returnmap}
\end{equation}
At the switches the adjacent expressions agree. For fixed $s$, their derivatives in $\eta$ are $1$, $2-s/T_\eta$ and $0$, respectively. The middle derivative lies in $[0,1]$ because $T_\eta\le s<2T_\eta$. Thus $Q_\eta(s)$ is nondecreasing and $1$-Lipschitz in $\eta$, including at zero by continuity. Applying these properties to \eqref{eq:slack} gives
\begin{equation}
 0\le Q_{\eta_{i+1}}(s)-Q_{\eta_i}(s)\le\eta_{i+1}-\eta_i\le s_i.
\end{equation}
Hence every adjacent incumbent gap remains at least $r$ even though neighbors complete their returns at different times.

Finally, check the front gap $p_J(t)-p_m(t)-r$. For $\delta>0$ on $[0,b]$, setting $c=\delta/(ab^2)\in(0,\tfrac{1}{4}]$ and $x=t/b\in[0,1]$ yields $g(t)/(ab^2)=(\tfrac{1}{2}+2c)x^2-x+\tfrac{1}{2}-c$ on $[0,\tfrac{1}{2}]$ (minimum $\tfrac{1}{8}-\tfrac{c}{2}\ge 0$ at $x=\tfrac{1}{2}$) and $g(t)/(ab^2)=(\tfrac{1}{2}-2c)(1-x)^2\ge 0$ on $[\tfrac{1}{2},1]$. For $\delta\le 0$ the incumbents stay still on $[0,b]$ and the gap is $\tfrac{1}{2}a(t-b)^2-\delta\ge 0$. For $t\ge b$, the front gap equals $\ell+Q_{\pos{\delta}}(t-b)-Q_\gamma(t-b)$. When $\delta\ge 0$, the $1$-Lipschitz property yields $Q_\gamma-Q_{\pos{\delta}}\le\gamma-\delta=\ell$. When $\delta<0$, $Q_{\pos{\delta}}=0$ and $Q_\gamma\le\gamma\le\ell$. Thus the front gap remains nonnegative throughout, completing the proof.
\end{proof}

\subsection{Which Agents Must Yield?}
The recursion $\eta_i=(\eta_{i+1}-s_i)_+$ shows how each gap absorbs demand. For $\delta>0$ the affected members form a suffix of size $\#\{i:S_i<\delta\}$. Theorem~\ref{thm:chain} minimizes every nondecreasing cost of the peak vector. Minimax optimality alone is weaker. Take two incumbents with $0<\delta\le s_1$, feasible deadlines $D_1\ge D_2$ and no budgets. The construction gives $(0,\delta)$. If member 1 copies member 2's acceleration, their gap stays constant and both return by $D_2$. Thus $(\delta,\delta)$ is also minimax optimal.
 
\emph{Neighbor computation.} With $a,b$ known, member $m$ checks its own constraints using $\eta_m=\pos{\delta}$. Each predecessor receives one scalar, subtracts its slack, truncates at zero and checks its deadline and budget. A zero message ends propagation. At most $m-1$ transmissions each way suffice for demands and a Boolean acknowledgment. A per-hop delay $\tau$ requires up to $2(m-1)\tau$ of advance notice. Controls start synchronously. At $\delta=S_i$ the minimum deadline is zero but its right limit is $b$.

\emph{Unequal limits.} With newcomer authority $a$, braking and order still imply the displacement bounds. Under the original conditions the construction suffices if each affected $a_i\ge a$. Conversely, $a_i b^2/2<\eta_i$ precludes admission regardless of return time since $i$ starts at rest. If each uses its own maximum on return, a faster rear member can close the gap too early. The common map in \eqref{eq:returnmap} then no longer applies. Intermediate limits remain open.

For common $a$, fixed incumbent deadlines $D_i$, optional budgets $B_i\ge 0$, goal offset $\ell\ge 0$, and $D_J\ge b$, define the admission capacity
\begin{equation}
 \begin{aligned}
 C_{\rm old}&=\min_i\bigl\{S_i+\tfrac{a}{4}\pos{D_i-b}^2\bigr\},\\
 C_{\rm budget}&=\min_i(S_i+B_i),\\
 C_{\rm new}&=\tfrac{a}{4}(D_J-b)^2-\ell,\\
 C&=\min\bigl\{v^2/(4a),C_{\rm old},C_{\rm budget},C_{\rm new}\bigr\}.
 \end{aligned}
 \label{eq:capacity}
\end{equation}
Under the velocity-cap hypothesis of Theorem~\ref{thm:chain}, joint feasibility within the target regime reduces to the scalar test $-\ell\le\delta\le C$ (omitting $C_{\rm budget}$ when no budgets are declared).  A deadline $D_i\le b$ requires $\delta\le S_i$, as encoded by the positive part.

For $\eta_i>0$, condition~\eqref{eq:olddeadline} is equivalent to
\begin{equation}
 D_i-b\ge 0,\qquad a(D_i-b)^2-4\eta_i\ge 0,
\end{equation}
and \eqref{eq:newdeadline} takes the identical form with $(D_J,\gamma)$ replacing $(D_i,\eta_i)$. Rational problem inputs therefore admit exact roundoff-free feasibility verification via integer arithmetic. If the formation cruises at constant velocity $c_0$ (references $x_i+c_0 t$), Galilean translation leaves accelerations and pairwise gaps unchanged, and Theorem~\ref{thm:chain} holds unchanged provided the absolute speed caps cover $[c_0-v,c_0+\sqrt{a\gamma}]$.
\section{Recovery With Coupled Separation Constraints}
\label{sec:recovery}

\subsection{Terminal Support Bounds}

An agent already in motion need not satisfy the hypotheses of Theorem~\ref{thm:chain}. For one coordinate reset the clock at $e$ and write $T=D-e>0$, $(p(0),v(0))=(p_e,v_e)$ and $|u|\le a$. The deadline requires
\begin{equation}
 |p(T)-g|\le\epsilon_p,\qquad |v(T)-w|\le\epsilon_v,
\end{equation}
with $\epsilon_p,\epsilon_v\ge 0$ and unchanged original terminal parameters $(g,w,D)$. The target increments and position kernel are
\begin{equation}
 m_0=w-v_e,\qquad m_1=g-p_e-Tv_e,\qquad k_\tau(s)=\pos{\tau-s}.
\end{equation}

\emph{Endpoint precheck.} The admissible velocity changes lie between $d_-$ and $d_+$. For a change $d$, the position moment ranges from $F_-(d)$ to $F_+(d)$, where
\begin{equation}
 \begin{aligned}
 d_-&=\max\{-aT,m_0-\epsilon_v\},\quad d_+=\min\{aT,m_0+\epsilon_v\},\\
 F_\pm(d)&=Td/2\pm(a^2T^2-d^2)/(4a).
 \end{aligned}
\end{equation}
The lens in Lemma~\ref{lem:lens} is convex and both $F_\pm$ are increasing on $[-aT,aT]$. Its projection onto the position moment for $d\in[d_-,d_+]$ therefore intersects the target interval exactly when
\begin{equation}
 d_-\le d_+,\quad m_1+\epsilon_p\ge F_-(d_-),\quad m_1-\epsilon_p\le F_+(d_+).
\end{equation}
This equivalence covers the scalar acceleration bound and terminal box alone. A rest-to-rest transfer of $1$~m in $2$~s passes for $a=1$~m/s$^2$. A speed cap of $0.5$~m/s limits the distance to $\int_0^2\min\{t,0.5,2-t\}\,dt=0.75$~m. With path or speed constraints the test is only necessary.

\begin{theorem}[Joint terminal support]
For any sign $\sigma\in\{-1,1\}$, time $\tau\in[0,T]$, and multipliers $(\lambda,\mu)\in\R^2$, every measurable input satisfying $|u(t)|\le a$ and the terminal box obeys
\begin{equation}
 \begin{aligned}
 \sigma p(\tau)\le\mathcal B_\sigma(\tau,\lambda,\mu)
 ={}&\sigma(p_e+\tau v_e)+\lambda m_0+\mu m_1\\
 &+|\lambda|\epsilon_v+|\mu|\epsilon_p\\
 &+a\int_0^T\bigl|\sigma k_\tau(s)-\lambda-\mu(T-s)\bigr|\,ds.
 \end{aligned}
 \label{eq:support}
\end{equation}
Moreover, taking the minimum of $\mathcal B_\sigma(\tau,\lambda,\mu)$ over any nonempty finite set of multiplier pairs remains a valid upper bound on $\sigma p(\tau)$.
\label{thm:support}
\end{theorem}

\begin{proof}
Integrating twice gives $p(\tau)=p_e+\tau v_e+\int_0^T k_\tau(s)u(s)\,ds$. The terminal box implies $\int_0^T u(s)\,ds=m_0+\delta_v$ and $\int_0^T(T-s)u(s)\,ds=m_1+\delta_p$ for some $|\delta_v|\le\epsilon_v$ and $|\delta_p|\le\epsilon_p$. Subtracting the affine term $\lambda+\mu(T-s)$ from $\sigma k_\tau(s)$ and adding its integral back via these two moments yields
\begin{equation}
 \begin{aligned}
 \sigma p(\tau)&=\sigma(p_e+\tau v_e)+\lambda(m_0+\delta_v)\\
 &\quad+\mu(m_1+\delta_p)+\int_0^T R(s)u(s)\,ds,\\
 R(s)&=\sigma k_\tau(s)-\lambda-\mu(T-s).
 \end{aligned}
\end{equation}
Applying Hölder's inequality with $|u(s)|\le a$ to the integral and bounding the terminal error terms by $|\lambda|\epsilon_v+|\mu|\epsilon_p$ proves \eqref{eq:support}.
\end{proof}

The choices $(\lambda,\mu)=(0,0)$ and $(\lambda,\mu)=(\sigma(\tau-T),\sigma)$ recover the forward and backward independent position envelopes, respectively. Retaining both baseline pairs alongside searched joint multipliers guarantees an envelope at least as tight as the intersection of separate position envelopes at every instant.

\subsection{A Conflict Missed by Separate Envelopes}

To illustrate why conditioning jointly on terminal position and velocity is essential, consider two scalar agents over $[0,2]$ with required separation $r=1$, zero terminal tolerances, and tuples $(p_0,v_0,g,w,a)$ given by
\begin{equation}
 (0,0,1,0,1)_L,\qquad (9/8,-1,57/8,7,4)_R.
\end{equation}
Both endpoint problems are individually reachable. The left agent applies $+1$ on $[0,1)$ and $-1$ on $[1,2]$ to reach $(1,0)$, while the right agent applies $+4$ throughout to reach $(57/8,7)$. The right agent's forward upper envelope is $U_R(t)=9/8-t+2t^2$, and the left agent's separate forward--backward lower envelope is
\begin{equation}
 L_L^{\rm ind}(t)=\max\bigl\{-t^2/2,\ 1-(2-t)^2/2\bigr\}.
\end{equation}
The resulting separate-envelope margin upper bound equals $1/8-t+5t^2/2$ on $[0,1/2]$ (minimum $+1/40$ at $t=1/5$) and $9/8-3t+5t^2/2$ on $[1/2,2]$ (minimum $+9/40$). The margin bound is positive throughout, so this test detects no conflict.

\begin{figure}[t]
 \centering
 \includegraphics[width=.91\columnwidth]{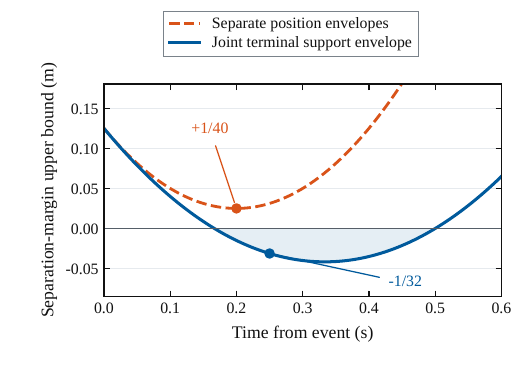}
 \caption{Upper bounds on the separation margin. The separate envelopes leave $+1/40$~m at their minimum. Joint conditioning certifies a deficit of $1/32$~m at $t=1/4$~s.}
 \label{fig:certificate}
\end{figure}

In contrast, choosing $(\sigma,\lambda,\mu)=(-1,1,-1)$ for the left agent at $\tau=1/4$ (where $m_0=0$, $m_1=1$) yields an exact integral of $31/32$ in \eqref{eq:support}, proving $p_L(1/4)\ge 1-31/32=1/32$. Combined with $U_R(1/4)=1$, every endpoint-feasible pair satisfies
\begin{equation}
 p_R(1/4)-p_L(1/4)-1\le -1/32<0.
\end{equation}
Figure~\ref{fig:certificate} shows the resulting sign change.

\subsection{Edge and Path Infeasibility Certificates}

Fix an edge $(i,j)$ and write $n=n_{ij}$ and $\kappa=\norm{n}_1$. By duality of the $\ell_1$ and $\ell_\infty$ norms, the projected acceleration limit is $\kappa a_i$, and the projected tolerances are $\kappa\epsilon_{p,i}$ and $\kappa\epsilon_{v,i}$. Use Theorem~\ref{thm:support} with both signs before each deadline and the terminal tube thereafter to bound $n^\top p_i(t)$ in $[L_i(t),U_i(t)]$. At $e$ use the measured value. A witness at any $t\in[e,H]$ with
\begin{equation}
 U_j(t)-L_i(t)-r_{ij}<0
 \label{eq:obstruction}
\end{equation}
certifies that no measurable bounded control can simultaneously satisfy the fixed corridor and the preserved terminal commitments. The same envelopes also yield necessary remaining displacement bounds for protected incumbents. Using $|n^\top(p_i(t)-\rho_i(t))|\le\kappa B$, we obtain
\begin{equation}
 \begin{aligned}
 B&\ge\frac{n^\top\rho_i(t)+r_{ij}-U_j(t)}{\kappa}, && i\in\mathcal I,\\
 B&\ge\frac{L_i(t)+r_{ij}-n^\top\rho_j(t)}{\kappa}, && j\in\mathcal I.
 \end{aligned}
 \label{eq:peaklower}
\end{equation}
Let $\underline B_e$ be the maximum of the bounds in \eqref{eq:peaklower} over the tested edges and times, the coordinatewise bounds and the current deviation. Every feasible continuation satisfies $\underline B_e\le B_e^{\rm tail}\le B$. Thus $\underline B_e>\bar B$ rules out a budgeted request.

\begin{corollary}[Common-direction paths]\label{cor:path}
Fix a time and one directed projection $n$. Let $y_i=n^\top p_i$ lie in a nonempty interval $[L_i,U_i]$ and impose $y_j-y_i\ge r_{ij}$ on every edge. Every directed path $P$ from $s$ to $q$ must satisfy
\begin{equation}
 L_s+\sum_{(i,j)\in P}r_{ij}\le U_q .
 \label{eq:path}
\end{equation}
On a DAG these inequalities are sufficient for the scalar interval system at that time.
\end{corollary}
\begin{proof}
Sum the edge inequalities and use both endpoint bounds. Conversely, traverse the DAG in topological order, starting each source at $L_j$, and set
\begin{equation}
 z_j=\max\bigl(\{L_j\}\cup\{z_i+r_{ij}:i\to j\}\bigr).
 \label{eq:dag}
\end{equation}
Induction gives $z_j$ as the largest starting lower bound plus path length ending at $j$, including the zero-edge path. Every feasible assignment dominates $z$. By \eqref{eq:path}, $z_j\le U_j$, so $z$ itself is feasible.
\end{proof}
Recording the maximizing predecessor recovers a violating path in linear time. A positive-length directed cycle is infeasible by summation. On the chain at $b$, take $L_i=x_i-B_i$ and $U_J=x_m+d-v^2/(2a)$. The path to $J$ gives $B_i\ge\delta-S_i$. Theorem~\ref{thm:chain} attains all resulting nonnegative bounds. Different normals cannot generally be combined this way. Passing the test at each sampled time leaves dynamic feasibility open.

\emph{Shared member.} Let $T=2$, $a=r=1$ and speed caps be at least 1. Outer agents start at $(\mp d,\pm1)$ and return with reversed velocity, forcing accelerations $\mp1$. The middle starts and ends at $(0,0)$. For $d\ge1.25$, on the left edge alone it can apply $(1,-1,1)$ for $(0.5,1,0.5)$~s, reversing signs for the right edge. At $t=1$ the outer gap $2d-1$ must reach 2.

\emph{When both tests are needed.} Put seven agents at $p_i=i+y_i$, $i=0,\ldots,6$, with unit lower bounds on adjacent gaps only, $T=2$, speed caps 7 and exact endpoints. Use the left agent of Section~IV-B for $y_0$ and $y_6=c-t+2t^2$ for the right (acceleration limit 4), $c\ge1/8$. Interior offsets move rest-to-rest from 0 to 1 with acceleration limit 2. Every proper subpath is feasible. A prefix can copy $y_0$. In a suffix excluding agent 0, interior offsets can wait until $1/2$, then apply $+16/9,-16/9$ for $3/4$ each. They stay below $y_6$, which is nonnegative and increases faster after $1/2$.

Separate bounds give minimum full-path margin $c-1/10$. At $t=1/3$, the joint multipliers of Section~IV-B give $y_0\ge1/18$, so \eqref{eq:path} requires $c\ge1/6$. This is sharp. Copying $y_0$ throughout the interior leaves margin $c-t+3t^2/2$ on $[0,1]$, increasing thereafter. Thus for $1/8\le c<1/6$ the conflict requires both joint endpoint information and the full path among these tests.

\subsection{Finding and Checking Witnesses}
At knots and midpoints we start Powell searches from both baseline pairs in $(\lambda/T,\mu)$ (100 iterations per start), also testing rational approximants with denominators up to 1024. Between deadlines the independent margin is the minimum of at most four convex quadratics, including affine holds. Minimize each at its endpoints and any interior stationary point.

For rational data, split the integrand in \eqref{eq:support} at $\tau$ and each affine zero. The sum of trapezoid areas is rational. A witness consists of the time, direction, path, active signed multipliers and negative margin. The sign certifies exclusion for the encoded data. For irrational normals or uncertain input coordinates, exclusion for the original geometry requires outward bounds on all data and a strictly negative upper endpoint of the margin interval.
\section{Planning and Event Continuation}
\label{sec:planning}
\subsection{Continuous Constraints on a Fixed Grid}
Use a grid $\mathcal T$ containing $e$, $H$ and all intervening deadlines. With constant acceleration $u_k$ on a cell of length $h_k$,
\begin{equation}
 p_{k+1}=p_k+h_kv_k+\tfrac12 h_k^2u_k,\quad
 v_{k+1}=v_k+h_ku_k.
 \label{eq:zoh}
\end{equation}
Velocity is affine in normalized time $s=(t-t_k)/h_k$, so endpoint checks suffice for its box constraints. Every signed position inequality in \eqref{eq:minpeak} has the form $q(s)=c_0+c_1s+c_2s^2\ge0$ on $[0,1]$, with coefficients affine in the decision variables. This includes the post-deadline position tube.

The interval nonnegativity criterion~\cite{henrion2006} writes $q(s)=[1\ \ s]Q[1\ \ s]^\top+\zeta s(1-s)$ with $Q\succeq0$ and $\zeta\ge0$. To see necessity, write $q=A(1-s)^2+Ks(1-s)+Cs^2$. Nonnegativity requires $A,C\ge0$ and $K\ge-2\sqrt{AC}$ by taking the infimum of $A/x+Cx$ over $x=s/(1-s)>0$. Choosing $\zeta=\max\{0,K\}$ leaves a positive semidefinite form. Conversely, the representation gives $q\ge0$. In the original basis, coefficient matching yields
\[
 Q=\begin{bmatrix}
 c_0 & (c_1-\zeta)/2\\
 (c_1-\zeta)/2 & c_2+\zeta
 \end{bmatrix}.
\]
The $2\times2$ semidefinite constraint is equivalent to
\begin{equation}
 \norm{(c_1-\zeta,\ c_0-c_2-\zeta)}_2\le c_0+c_2+\zeta,\quad\zeta\ge0 .
 \label{eq:soc}
\end{equation}
The primary problem is therefore a single second-order cone program (SOCP) for the given corridors and grid. Denote its optimum by $V_{\mathcal T}^{\rm pc}$. The six-degree-of-freedom (six-DoF) baseline minimizes effort in a second pass. Alternatively, minimizing $B+\rho J_u$ with $J_u=\sum_{i,k}h_k\|u_{i,k}\|_2^2$ and $\rho>0$ trades peak for effort in one solve. An epigraph cone for $J_u$ gives an SOCP.

\subsection{Verification and Bounds}
We reintegrate each candidate using \eqref{eq:zoh}, checking quadratic extrema, input and speed limits, terminal motion and the peak. A rigorous upper bound requires exact feasibility, whereas the numerical checks allow small residuals.

Let $V_*$ be the optimum of \eqref{eq:minpeak} over measurable controls. Replace \eqref{eq:zoh} by \eqref{eq:lenscone} in each coordinate and impose path constraints only at knots, retaining exact holds. The resulting minimum nodal peak $L_{\mathcal T}$ satisfies
\[
 L_{\mathcal T}\le V_*\le V_{\mathcal T}^{\rm pc}.
\]
For $h=\max_k h_k$, define $U_{\mathcal T}$ as the minimum nodal peak of the tightened moment model in Appendix~\ref{app:grids} plus $a_{\mathcal I}h^2/8$. It bounds $V_*$ from above when feasible. Its reconstruction may switch within a cell, so it need not bound $V_{\mathcal T}^{\rm pc}$ from above.

\begin{proposition}[Bounds under refinement]\label{prop:bounds}
For a fixed finite roster and horizon, take nested deadline-aligned grids with $h\to0$. Then $L_{\mathcal T}\uparrow V_*$. If the continuous problem is infeasible, some finite outer model is infeasible. Assume a feasible trajectory of peak $f_S$ has uniform slack $\sigma_r>0$ in each tightened hard inequality $r$. For tightenings $m_r$ with $\theta=\max_r m_r/\sigma_r\le1$, we have
\begin{equation}
 0\le U_{\mathcal T}-L_{\mathcal T}\le
 \theta(f_S-L_{\mathcal T})+a_{\mathcal I}h^2/8,
 \quad a_{\mathcal I}=\max_{i\in\mathcal I}a_i .
 \label{eq:inner}
\end{equation}
\end{proposition}
The convergence proof in Appendix~\ref{app:grids} concerns the moment relaxation. A fixed control grid can miss a necessary switch. Moving from $(0,0)$ to $(1,0)$ in $2$~s with $a=1$ requires $+1$ then $-1$, switching at $1$~s by equality in Lemma~\ref{lem:lens}. Every uniform grid of $3^k$ cells misses that switch. In the chain construction, inserting all switching times yields exact attainment even at contact.

With uniform strict slack in the hard position inequalities, averaging mixed controls gives $V_{\mathcal T}^{\rm pc}\to V_*$ (Appendix~\ref{app:grids}). Mandatory contact rules out this argument.

\subsection{Switching at Arrivals}
\begin{proposition}[Conditional concatenation]\label{prop:preservation}
Start with a verified plan. Suppose that at each of finitely many increasing event times a verified replacement or fallback starts at the actual continuous state, covers every physically present agent, and satisfies separation and all retained commitments to $H$. With instantaneous switching the executed trajectory preserves safety and the original deadlines.
\end{proposition}
\begin{proof}
At each switch the prefix is valid up to the event and the new plan is valid from that same state on the original clock. Induction over the events proves the claim.
\end{proof}
For latency $\Delta$, execute a verified contingency through $e+\Delta$, covering any entrant already present. Plan from the predicted switch state with remaining times $D_i-e-\Delta$ and enforce any intervening deadlines on the contingency. For position prediction errors bounded by $b_i$ in infinity norm, reserve $(b_i+b_j)\|n_{ij}\|_1$ in separation while these bounds hold. Switch only after validating the actual state and continuation. Otherwise retain a valid fallback or keep the entrant outside. Proposition~\ref{prop:preservation} does not ensure that a fallback exists.
\section{Quadrotor Execution and Tracking Error}
\label{sec:quadrotor}
\subsection{Plant and Replanning Protocol}
The seven-vehicle simulation uses a Newton--Euler rigid body with diagonal inertia $J$, attitude $R$, body rate $\omega$, actual rotor thrusts $f_\ell$, and clipped thrust commands $f_\ell^{\rm cmd}$. With thrust along the body $z$-axis and mixer torque $\tau$, the dynamics are
\begin{equation}
\begin{aligned}
 m\dot v^a&=(\textstyle\sum_\ell f_\ell)Re_3-mge_3+RF_b,\qquad \dot R=R\widehat\omega,\\
 J\dot\omega&=\tau-\omega\times J\omega-D_\omega\omega,\qquad
 \dot f_\ell=(f_\ell^{\rm cmd}-f_\ell)/\tau_m .
\end{aligned}
\end{equation}
The superscript $a$ denotes the simulated vehicle. For body-frame airspeed $z=R^\top(v^a-V_w)$, drag is $F_b=-(D_l+\norm{z}_2D_q)z$. Both planners drive the same geometric tracker~\cite{lee2010se3,folk2023rotorpy}. The controller compensates nominal still-air drag. Reference acceleration, position and velocity feedback determine the desired force. The mixer maps collective thrust and attitude feedback torque to four rotor commands.

The formation translates at $(2,2,0)$~m/s. Five incumbents are due at $3$~s. Requests at $1$ and $1.8$~s have deadlines $4$ and $4.8$~s. The horizon ends at $6$~s. Table~\ref{tab:quad} uses common entrant states, normals along reference offsets and a paused clock during planning. Replans start at measured positions and velocities and retain attitude, body rate and thrust. In the separate weight and delay studies, new normals follow relative positions at activation. Appendix~\ref{app:plant} specifies the plant and the $250$~ms switching protocol.

The grid includes switches and deadlines with step at most $0.25$~s. Component limits are $2$~m/s$^2$ and $8$~m/s. The second pass in Table~\ref{tab:quad} caps the peak at $\max\{B_{\rm solver},B_{\rm replay}\}+2\times10^{-7}$~m using reported and reintegrated peaks. The added allowance limits drift in the objective. The separate $10^{-6}$ residual tolerance in SI units sets the precision of the feasibility checks. If the effort pass fails validation the primary plan remains in force.

\subsection{Conditional Transfer and Sampled Evidence}
Suppose $\norm{p_i^a-\bar p_i}_\infty\le\epsilon_i$ throughout each executed interval, where $\bar p_i$ is the nominal plan. If
\begin{equation}
 n_{ij}^\top(\bar p_j-\bar p_i)\ge
 r_{ij}+\norm{n_{ij}}_1(\epsilon_i+\epsilon_j),
 \label{eq:trackinginflation}
\end{equation}
then H\"older's inequality gives physical separation at least $r_{ij}$. The triangle inequality bounds the difference between actual and planned episode peaks by $\max_{i\in\mathcal I}\epsilon_i$. For radii $0.25$~m and $\epsilon_i=0.08$~m we use $0.5+0.16\norm{n_{ij}}_1$~m. The terminal position allowance is $0.015$~m for planning plus $0.035$~m for tracking. The corresponding velocity allowances are $0.02$ and $0.06$~m/s.

For a sample interval of duration $h_k$, let $V_i$ bound endpoint speed and $A_i$ bound translational acceleration throughout the cell. The closest sample is at most $h_k/2$ away, so a conservative allowance for loss of pairwise separation is
\begin{equation}
 \frac{h_k}{2}\big[V_i+V_j+(A_i+A_j)h_k\big].
\end{equation}
For position error, replace the speed sum by the largest endpoint relative speed and use the sum of vehicle and reference acceleration bounds. For velocity error against an affine continuation, add $A_i h_k/2$ to the endpoint maximum. These bounds apply to the recorded trajectories. An online monitor would have to bound the tracking error through the next reaction interval under saturated thrust and bounded disturbances, then switch to a verified contingency before a possible tube violation.
\section{Numerical Results}
\label{sec:experiments}
\subsection{Joint Attainment and Network Effects}
Across 1,000 feasible chains (7,909 incumbents), the maximum peak discrepancy and spacing deficit at endpoints and interior quadratic extrema were below $4\times10^{-15}$ and $1.4\times10^{-14}$~m. Chain sizes were uniform on $\{1,\ldots,15\}$ (seed 20261230), cycling through negative, zero, interior and upper-bound braking excesses. Fourteen coordinatewise optimizations matched the predicted peaks within $9.52\times10^{-11}$~m.

On 200 scalar DAGs (50 each with $3,5,10,20$ nodes), \eqref{eq:dag} agreed with linear programming. Of these, 99 were feasible, individual edges excluded 61 and longer paths excluded 40 more.

For $d=1.25,1.26,\ldots,1.55$~m the three-agent edge maneuvers have minimum gap $d-0.25$~m. The path excludes 25 of 31 cases. For the seven-agent chain of Section~IV-C, $c=1/8+k/240$, $k=0,\ldots,11$, the joint path test at $1/3$~s excludes ten cases missed by every proper subpath and by independent bounds. The remaining two are feasible.

\subsection{A Case With a Known Continuous Optimum}
In Appendix~\ref{app:gridexample}, a stationary incumbent must yield despite zero history. A feasible control attains $V_*=0.36$~m on all four grids. The nodal gap depends on the closest knot to $1.6$~s and can remain constant under refinement (Table~\ref{tab:grid}).

\begin{table}[t]
\centering
\caption{Zero-History Admission With a Known Optimum (m)}
\label{tab:grid}
\setlength{\tabcolsep}{4.6pt}
\begin{tabular}{rrrrr}
\toprule
Cells & $L_{\mathcal T}$ & $V_*$ & $V_*-L_{\mathcal T}$ & Energy peak\\
\midrule
8 & 0.3550000 & 0.3600 & 0.0050000 & 0.37594 \\
16 & 0.3550000 & 0.3600 & 0.0050000 & 0.37232 \\
32 & 0.3596875 & 0.3600 & 0.0003125 & 0.37148 \\
64 & 0.3596875 & 0.3600 & 0.0003125 & 0.37129 \\
\bottomrule
\end{tabular}
\end{table}
As a check we added constraints at violating extrema until residuals fell below $10^{-8}$ (HiGHS for peak, SLSQP for effort). The numerical peak matched within $10^{-8}$~m. At 64 cells Energy yielded $0.3713$~m.

\subsection{Flight-Derived Admission Tasks}
We sampled nine NTU VIRAL flights~\cite{viral} and five MILUV flights~\cite{miluv} at one and two thirds of each record. A local linear fit to past positions estimates each state. NTU pairs the Leica prism track with a synthetic entrant. MILUV assigns two simultaneous tracks to incumbents and one to the entrant. Decisions and targets are counterfactual.

For recovery, minimum peak generated a common prefix with a replan at $1$~s. At $1.5$~s an entrant closes at $1$ or $2$~m/s from $1.125$~m beyond the outermost projection toward the first entrant from the centroid. Its target adds at least $0.125$~m clearance. All methods share the state, history, corridors, original protected set, $4$~s deadline, $0.5$~s grid and $10^{-4}$ position and velocity tolerances in SI units.

Two MILUV initial failures removed four recovery requests. The 80 remaining tasks plus six overlaps (Section~\ref{sec:overlap}) gave 67 joint successes and 19 corridor exclusions. Events within flights are dependent.

Our primary comparator, Energy, minimizes $J_u$ under identical constraints. Warm adapts IMPC-DR~\cite{impcdr} (\texttt{2a64102712a6}) from an Energy seed, retaining buffered Voronoi planes, warning penalties and deadlock updates. It adds shared deadlines and continuous quadratic midpoint partitions. It returns the last verified plan after five synchronous updates, failure or nodal position changes below $10^{-5}$~m in every component.

\begin{figure*}[t]
 \centering
 \includegraphics[width=.95\textwidth]{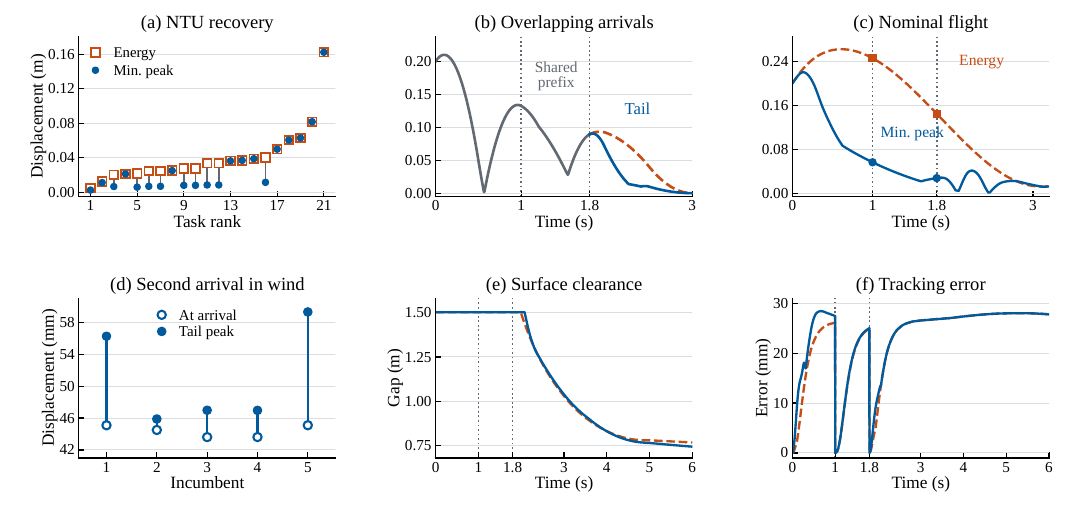}
 \caption{Displacement and execution across arrivals (vertical lines). Blue denotes minimum peak and orange denotes Energy. (a) NTU tail peaks ranked by Energy. (b) Maximum incumbent deviation for the planar overlap with a shared prefix (gray). (c) Nominal six-DoF displacement, with markers at arrivals. (d) Individual deviations at the second arrival and subsequent peaks under wind for minimum peak. (e) Minimum sampled surface clearance and (f) maximum sampled tracking error across active vehicles or pairs and all three plants at each time.}
 \label{fig:events}
\end{figure*}

\subsection{Episode Peaks, Tail Peaks and Control Effort}
We reintegrated all 201 plans (Table~\ref{tab:paired}). For comparator $C$ and metric $B$, report
\begin{equation}
 R_C=\operatorname{median}_{k:\,B_k^C>10^{-6}\,{\rm m}}
 \left(1-\frac{B_k^{\rm proposed}}{B_k^C}\right).
 \label{eq:relative}
\end{equation}
Differences up to $10^{-6}$~m count as ties.

\begin{table*}[t]
\centering
\caption{Mean Displacement (m) by Event and Method on the 67 Jointly Valid Tasks}
\label{tab:paired}
\setlength{\tabcolsep}{5pt}
\begin{tabular}{lrr rrr rrr rrr}
\toprule
 & & &\multicolumn{3}{c}{Episode peak}&\multicolumn{3}{c}{Tail peak}&\multicolumn{3}{c}{Increment $\Delta B_e$}\\
\cmidrule(lr){4-6}\cmidrule(lr){7-9}\cmidrule(lr){10-12}
Task & $n$ & History & Min. & Energy & Warm & Min. & Energy & Warm & Min. & Energy & Warm\\
\midrule
NTU initial & 18 & 0 & 0.1188 & 0.4352 & 0.4410 & 0.1188 & 0.4352 & 0.4410 & 0.1188 & 0.4352 & 0.4410 \\
NTU recovery & 21 & 0.1110 & 0.1110 & 0.1110 & 0.2121 & 0.0314 & 0.0403 & 0.2062 & 0 & 0 & 0.1011 \\
MILUV initial & 8 & 0 & 0 & 0.0044 & 0.4214 & 0 & 0.0044 & 0.4214 & 0 & 0.0044 & 0.4214 \\
MILUV recovery & 16 & 0 & 0 & $1.24{\times}10^{-5}$ & 0.1339 & 0 & $1.24{\times}10^{-5}$ & 0.1339 & 0 & $1.24{\times}10^{-5}$ & 0.1339 \\
Overlap & 4 & 0.2100 & 0.2100 & 0.2100 & 0.2100 & 0.0543 & 0.0557 & 0.0600 & 0 & 0 & 0 \\
\bottomrule
\end{tabular}\par
\smallskip
{\footnotesize Min. denotes minimum peak. Means below $10^{-6}$~m are displayed as zero. For initial tasks the prefix contains no prior deviation.}
\end{table*}

Minimum peak improved on Energy in all 18 initial NTU tasks (median $75.0\%$). On all 21 recovery tasks, history fixed both episode peaks.

Tail peaks fell in 11 cases and tied in ten (Fig.~\ref{fig:events}(a)). The mean fell from $0.0403$ to $0.0314$~m (median paired reduction $10.5\%$), while mean effort rose from $4.32$ to $7.11$~m$^2$/s$^3$. Table~\ref{tab:paired} gives absolute values for MILUV because minimum peaks were numerically zero.

With five updates, Warm met the stopping tolerance in 15 of 67 runs. With a 50-update limit, event 0 of \texttt{eee\_01} required 33 updates initially and 18 in recovery ($1$~m/s). Peaks of $0.7204$ and $0.2214$~m differed by less than $10^{-6}$~m from update five.

Re-solving all 39 NTU tasks on nested $0.5,0.25,0.125$~s grids changed no initial peak by more than $10^{-8}$~m. Mean recovery peaks were $0.03136,0.03109,0.03108$~m (largest reduction $0.00367$~m). Thus the initial median $0.0438$~m gap to the numerical outer dual objective does not measure the observed refinement gain.

Executing each initial Energy plan to $1.5$~s without the $1$~s replan yielded 35 valid NTU pairs from 36 requests. All 21 previously valid requests remained valid, with different entry states and geometry. Minimum peak reduced all 35 tail peaks (mean $0.4672$ to $0.4309$~m, median reduction $0.41\%$). Mean effort rose from $6.36$ to $19.86$~m$^2$/s$^3$.

To measure the cost of reducing displacement at matched states, we minimized $J_u$ with cap $(1-\beta)B_E+\beta B_M+2\times10^{-7}$~m, where $B_E,B_M$ are Energy and minimum tail peaks. For $\beta=0,0.25,0.5,0.75,1$, mean initial NTU efforts were $4.94,5.01,5.25,5.88,12.77$~m$^2$/s$^3$. At $0.75$ the mean peak was $0.1979$~m. Recovery efforts were $4.321,4.321,4.322,4.327,4.364$. The tightest cap thus preserved the minimum peak to numerical tolerance while reducing mean effort from $7.11$ to $4.364$~m$^2$/s$^3$.

\subsection{Evaluation of Infeasibility Certificates}
Of 86 tasks evaluated with rational arithmetic, endpoint tests excluded two overlaps and independent envelopes at knots and midpoints excluded 15 NTU and one MILUV task. Minimizing the quadratic bounds between knots excluded one further MILUV task at $t\approx3.988759$~s (margin upper bound $-6.628\times10^{-5}$~m, Appendix~\ref{app:offgrid}). Median times per instance were $0.32$, $2.23$ and $1.18$~ms on 86, 84 and 68 inputs (Python, Xeon Platinum 8573C). Certificates apply to the encoded binary inputs. Joint and path tests added no exclusions here. For the 17 envelope exclusions, we reset each normal to the normalized sum of the unit relative directions at entry and at $H$ (along $c_j(H)-c_i(H)$). Both MILUV cases then admitted verified plans. The other 15 remained unresolved.

\subsection{Overlapping Arrivals}\label{sec:overlap}
Five agents follow $(2t,2t)$ with the horizontal offsets and initial errors of Appendix~\ref{app:plant}~\cite{base2026}. In SI units the per-axis acceleration and speed limits are 2 and 8, with radius $0.25$. Entrants target offsets $(-2,0)$ and $(-2,\sqrt3)$. The first enters at $1$~s, the second at $1.8$ or $2.4$~s with closing speed $1,2$ or $3$~m/s. Each deadline is $3$~s after entry. We check through $6$~s.

Both $3$~m/s cases fail the endpoint test. Otherwise the $0.2100$~m record at $0.10$~s persists. Minimum peak, Energy and Warm tails were $0.09046,0.09332,0.10179$~m at the earlier entry (Fig.~\ref{fig:events}(b)) and $0.01815$~m each at the later one.

\subsection{Seven-Quadrotor Execution and Replanning Time}
At $2$~ms intervals, let $d_i(t)=\norm{p_i^a(t)-\rho_i(t)}_\infty$ for the original five members, $M_i(e)=\max_{e\le t\le6}d_i(t)$, $A(e)=\max_i d_i(e)$ and $P(e)=\max_i M_i(e)$. Table~\ref{tab:quad} distinguishes the inherited deviation $A$ from the tail peak $P$.

\begin{table*}[t]
\centering
\caption{Seven-Quadrotor Execution: Inherited Displacement, Remaining Peaks, Stage Effort and Safety}
\label{tab:quad}
\setlength{\tabcolsep}{1.85pt}
\renewcommand{\arraystretch}{1.1}
\begin{tabular*}{\textwidth}{@{\extracolsep{\fill}}ll*{13}{r}@{}}
\toprule
& & \multicolumn{2}{c}{Episode} & \multicolumn{2}{c}{Arrival 1} & \multicolumn{2}{c}{Arrival 2} & \multicolumn{3}{c}{Effort ($\mathrm{m}^2/\mathrm{s}^3$)} & \multicolumn{4}{c}{Guarded extrema}\\
\cmidrule(lr){3-4}\cmidrule(lr){5-6}\cmidrule(lr){7-8}\cmidrule(lr){9-11}\cmidrule(lr){12-15}
Plant & Planner & $P(0)$ & $t_{\max}$ & $A_1$ & $P_1$ & $A_2$ & $P_2$ & $J_0$ & $J_1$ & $J_2$ & $c^-$ & $E_{\rm tr}^+$ & $E_p^+$ & $E_v^+$\\
& & (m) & (s) & (m) & (m) & (m) & (m) & & & & (m) & (m) & (m) & (m/s)\\
\midrule
Nominal & Min. & 0.2201 & 0.136 & 0.0570 & 0.0570 & 0.0283 & 0.0419 & 5.200 & 0.281 & 8.630 & 0.7377 & 0.0194 & 0.0159 & 0.0320 \\
Nominal & Energy & 0.2619 & 0.612 & 0.2457 & 0.2457 & 0.1450 & 0.1450 & 0.413 & 0.252 & 1.254 & 0.7614 & 0.0066 & 0.0150 & 0.0227 \\
Wind & Min. & 0.2198 & 0.134 & 0.0564 & 0.0593 & 0.0451 & 0.0593 & 5.200 & 0.299 & 4.238 & 0.7615 & 0.0164 & 0.0237 & 0.0250 \\
Wind & Energy & 0.2580 & 0.578 & 0.2389 & 0.2389 & 0.1296 & 0.1296 & 0.413 & 0.240 & 1.240 & 0.7615 & 0.0119 & 0.0220 & 0.0250 \\
Perturbed & Min. & 0.2208 & 0.138 & 0.0842 & 0.0842 & 0.0621 & 0.0633 & 5.200 & 0.299 & 1.195 & 0.7378 & 0.0285 & 0.0430 & 0.0258 \\
Perturbed & Energy & 0.2600 & 0.570 & 0.2410 & 0.2410 & 0.1309 & 0.1309 & 0.413 & 0.237 & 1.239 & 0.7615 & 0.0281 & 0.0430 & 0.0250 \\
\bottomrule
\end{tabular*}\par
\smallskip
\begin{minipage}{.99\textwidth}\footnotesize
Min. denotes minimum peak. $A_j=A(e_j)$ and $P_j=P(e_j)$ for $e_1=1$ and $e_2=1.8$~s. $t_{\max}$ is the first peak time. Stages start at $0$, $1$ and $1.8$~s. Bounds cover clearance, tracking and terminal errors. Perturbed includes wind.
\end{minipage}
\end{table*}

All six episode peaks in Table~\ref{tab:quad} preceded entry (Fig.~\ref{fig:events}(c)). Relative to Energy, $P_1$ fell by $65.1$--$76.8\%$ and $P_2$ by $51.6$--$71.1\%$. Energy had $P_j=A_j$ at both arrivals. For minimum peak, $P_2-A_2$ was $13.6$, $14.2$ and $1.2$~mm for nominal, windy and perturbed flight, respectively.

Minimizing the peak reduced every $M_i$ at both entries in all three plants. In wind, member 2 peaked first ($0.128$~s after entry 2), member 1 last ($0.508$~s), and member 5 highest ($59.3$~mm, Fig.~\ref{fig:events}(d)). Members 1 and 5 used $98.8\%$ of the incumbents' final-stage effort.

Nominal pre-entry effort under minimum peak was $12.6$ times that under Energy. We replanned to $6$~s without further arrivals from twelve states (two histories, three plants, two entries) under both objectives. Ten pairs tied within $10^{-6}$~m. Only the second nominal and windy entries on minimum-peak histories improved, by $2.32$ and $1.17$~mm. In the former, Energy, $\beta=0.75$ and full peak priority gave $(B,J_u)$ of $(0.03075,1.168)$, $(0.02901,1.247)$ and $(0.02843,8.630)$ in SI units. These planned gains are much smaller than the cross-history differences in Table~\ref{tab:quad}.

Both policies met all tested commitments (Fig.~\ref{fig:events}(e)--(f)).

\emph{Computation.} With $2$ and $1.2$~s left, median times were $65.16$ and $76.01$~s for minimum peak versus $33.79$ and $29.02$~s for Energy. Direct two-pass medians fell to $0.55$ and $0.90$~s. The second windy replan took $2.72$~s.

\emph{Regularization.} In a separate nominal sweep from stage 0, we replaced two passes ($10^{-5}$~m allowance) with one at $\rho=0.002$ in SI units. Then $P_1$ rose from $0.0570$ to $0.0867$~m and $P_2$ fell from $0.0394$ to $0.0221$~m. Total effort fell $61.6\%$ ($11.60$ to $4.45$~m$^2$/s$^3$), $J_2$ fell $81.0\%$ ($6.13$ to $1.165$) and clipping fell from $0.43\%$ to zero. These peaks were $64.7\%$ and $84.7\%$ below Energy.

{\interlinepenalty=10000\emph{Delayed activation.} Under wind, the same weight with a $250$~ms delay gave $P_1=0.0798$ and $P_2=0.0184$~m, effort $4.802$~m$^2$/s$^3$, no clipping and minimum sampled surface clearance $0.781$~m. Planning took $171.0$ and $239.4$~ms in the original run and $300.5$ and $431.4$~ms on replay (Appendix~\ref{app:plant}).\par}
\section{Conclusion}
\label{sec:conclusion}
On an ordered chain, each gap absorbs part of the braking demand before it reaches the next member. A single maneuver attains all individual displacement minima. In moving formations, joint terminal constraints can reveal path conflicts, though simpler tests accounted for all 19 benchmark exclusions. In the seven-quadrotor study, the two planners reached different entry states. When we replanned from identical states, the predicted peaks tied in ten of twelve comparisons.

\clearpage
\appendices
\section{Realization of the Endpoint Moments}
\label{app:lens}
\begin{proof}[Proof of Lemma~\ref{lem:lens}]
Integrating the dynamics by parts yields $w=\int_0^h u(s)\,ds$ and $z=\int_0^h(\tfrac{h}{2}-s)u(s)\,ds$. Fix $w\in[-ah,ah]$, set $\alpha=(h+w/a)/2\in[0,h]$, and define the bang--bang control $u^+$ taking $+a$ on $[0,\alpha)$ and $-a$ on $[\alpha,h]$. For any admissible input $u$ with the same integral $w$, subtracting the vanishing term $\int_0^h(\tfrac{h}{2}-\alpha)(u^+-u)\,ds=0$ gives
\begin{equation}
 z(u^+)-z(u)=\int_0^h(\alpha-s)\bigl(u^+(s)-u(s)\bigr)\,ds\ge 0.
\end{equation}
Since the integrand is nonnegative on both sides of $\alpha$, $u^+$ achieves the maximum centered moment $C=\tfrac{ah^2}{4}-\tfrac{w^2}{4a}$. Symmetrically, applying $-a$ on $[0,(h-w/a)/2)$ followed by $+a$ gives $u^-$ attaining $-C$. When $C>0$, the convex combination $\theta u^++(1-\theta)u^-$ with $\theta=(1+z/C)/2\in[0,1]$ realizes $(w,z)$ exactly with at most three constant segments after merging switch points. When $C=0$, the constant input $u\equiv w/h$ attains the endpoints.
\end{proof}

\section{Convergence and the Tightened Moment Model}
\label{app:grids}
\begin{proof}[Proof of Proposition~\ref{prop:bounds}]
Write $\ell_p,\ell_v$ for the linear interpolants on a cell of length $d$. A coordinate with $|\ddot p|\le a$ satisfies
\begin{equation}
 |p-\ell_p|\le ad^2/8,\qquad |v-\ell_v|\le ad/2 .
 \label{eq:interp}
\end{equation}
Indeed, at elapsed time $s$ the parabolas $\ell_p\pm as(d-s)/2$ bound $p$ by convexity and concavity. For $v$ the weighted endpoint errors sum to at most $2as(d-s)/d$ by Lipschitz continuity.

\emph{Outer limit.} Every feasible trajectory projects onto feasible nodes. Conversely, reconstruct any feasible nodes cell by cell and coordinate by coordinate by Lemma~\ref{lem:lens}. On a hold of positive duration, $\epsilon_{p,i}=0$ fixes position and its derivative. If only $\epsilon_{v,i}=0$, propagate the constant position offset with velocity $w_i$. In both cases impose these equalities on the nodes and reconstruct the exact affine hold. A deadline at $H$ imposes just \eqref{eq:terminal} at that instant. Keeping only the coarse nodes of a fine reconstruction gives admissible coarse moments, with no increase in nodal peak. Thus the lower bounds are monotone and bounded above by $V_*$.

If all levels are feasible, take nodal minimizers, which exist by boundedness of the states and closedness of the finite constraints. Reconstructed velocities are uniformly Lipschitz and bounded by the initial speeds plus the acceleration limits times $H-e$. Positions and velocities therefore have a jointly uniformly convergent subsequence by Arzel\`a--Ascoli. Its limit satisfies $p(t)=p(e)+\int_e^t v(s)\,ds$, and $v$ retains the Lipschitz bound, giving admissible accelerations almost everywhere. On each side of every deadline the constraints are affine in state and time. Their interpolants satisfy all nodal inequalities throughout each cell. By \eqref{eq:interp}, every residual of the reconstructed curves tends uniformly to zero. Endpoint conditions, holds and closed path constraints pass to the limit. The continuous peak differs from the nodal peak by at most $a_{\mathcal I}h^2/8$, so the limiting trajectory attains $\lim L_{\mathcal T}$. This proves convergence and, by contradiction, finite exclusion for infeasible problems. No strict slack is needed here.

\emph{Inner construction.} Tighten hard inequalities at both ends of each applicable cell. Use $m_r=(a_i+a_j)\norm{n_{ij}}_1 h^2/8$ for projected separation, $a_i h^2/8$ for position tubes and any hard componentwise peak budget, and $a_i h/2$ for componentwise speed and velocity tubes. These follow from \eqref{eq:interp} and the triangle inequality. Keep exact endpoint equalities, initial data and exact holds fixed, without tightening them. The objective epigraph is distinct from a hard budget. For nodal peak $b_{\rm node}$, reconstruction gives a continuous peak of at most $b_{\rm node}+a_{\mathcal I}h^2/8$ by \eqref{eq:interp}. Minimizing this expression over the tightened nodes gives $U_{\mathcal T}$.

Combine the outer minimizer with the nodes of the strict witness using weights $1-\theta$ and $\theta$, respectively, taking $\theta=0$ when there are no tightenings. The moment sets are convex, all equalities persist and each hard inequality gains slack at least $\theta\sigma_r\ge m_r$. The mixed nodal peak is at most $(1-\theta)L_{\mathcal T}+\theta f_S$ by convexity. Adding the objective interpolation error proves \eqref{eq:inner}.
\end{proof}

\emph{Convergence of the grid planner.} For $H>e$, suppose a feasible witness has uniform positive slack in all hard position inequalities (including terminal tubes). Mix an optimum with a fraction $\sqrt{h/(H-e)}$ of this witness and replace each mixed input by its cell average. Accelerations remain admissible. Velocities interpolate mixed nodal values, preserving speed and deadline-aligned velocity boxes. By \eqref{eq:interp}, each position coordinate changes by at most $a_i(H-e)h/2$ after integration. For finitely many linear position constraints this $O(h)$ error is absorbed by the $O(\sqrt h)$ slack for small $h$. The peak converges by continuity, hence $V_{\mathcal T}^{\rm pc}\to V_*$ under this additional hypothesis.

\emph{Model size and benchmark timing.} For $N$ agents in dimension $d$, $M$ constrained pairs and $K$ intervals, states and controls require $O(KNd)$ variables. Each interval has $O(Nd+M)$ scalar quadratic inequalities, each using one auxiliary scalar and one cone of fixed dimension in \eqref{eq:soc}. Thus the formulation size is $O(K(Nd+M))$, quadratic in $N$ for a complete pair graph at fixed $K,d$. This count does not predict factorization time.
In the double-integrator benchmarks, Python 3.12, CVXPY 1.9 and Clarabel 0.11 were used with tolerances $10^{-9}$ for peak and Energy and $10^{-8}$ for Warm. For two, three, four and seven agents, median primary wall times were $0.64$, $0.80$, $1.13$ and $16.24$~s, respectively. Solver times were $4.5$, $4.6$, $10.5$ and $40.5$~ms. Independent verification took $1.69$, $1.03$, $0.82$ and $2.63$~ms. Direct sparse assembly on these 67 tasks gave median assembly/solver/wall times in ms of $0.98/2.91/4.13$, $1.28/2.90/4.36$, $1.90/6.03/8.32$ and $4.13/24.30/29.64$, respectively, excluding verification. These are separate from the rigid-body timings.

\section{An Exact Continuous Optimum and Its Nodal Relaxation}
\label{app:gridexample}
Take $r=a=1$, speed cap $2$, $D_1=D_J=4$ and initial states $(0,0)$ and $(1.92,-1.6)$ in SI units. The final positions are $0$ and $1.6$, both at rest. The incumbent waits at its reference until the event, so the historical peak is zero. The eight successive half-second accelerations in m/s$^2$ are
\begin{align*}
u_1&=(-0.66,0,0.46,1,-0.32,-0.32,-0.08,-0.08),\\
u_J&=(1,1,1,1,0.28,0.28,-0.68,-0.68).
\end{align*}
Integration gives the prescribed endpoints. Clearance reaches zero at $1.5$~s, stays zero through $2$~s and then rises to $0.6$~m. During contact, $p_1(t)=-0.36+(t-1.6)^2/2$. The incumbent moves monotonically on each side of $1.6$~s. Its peak is $0.36$~m, which equals the lower bound $\eta_1$ in Theorem~\ref{thm:chain}. Subdivision preserves this control, so $V_{\mathcal T}^{\rm pc}=V_*=0.36$~m on every dyadic refinement of the eight-cell grid.

Let $d_{\mathcal T}=\min_k|t_k-1.6|$. At the closest knot, \eqref{eq:newforward} and separation force a displacement of at least $0.36-d_{\mathcal T}^2/2$. The control above attains this nodal maximum. Hence, in SI units,
\[
 L_{\mathcal T}=0.36-\tfrac12 d_{\mathcal T}^2,\qquad
 V_*-L_{\mathcal T}=\tfrac12 d_{\mathcal T}^2 .
\]
Table~\ref{tab:grid} reports this difference. The feasible control proves the optimum directly, without evaluating $U_{\mathcal T}$ or assuming strict slack.

\section{An Off-Grid Exclusion on MILUV}
\label{app:offgrid}
Consider the second initial request on the MILUV flight \texttt{default\_3\_zigzag\_0}. Agent $i$ is the second incumbent and $j$ is the entrant. The projection direction is $n\approx (0.222974,0.972913,-0.061010)^\top$. Let $S=\norm n_1$ and let $s=4-t$ be the time to the common deadline. In SI units, $a_i=a_j=2$, $r_{ij}=0.5$, and each terminal tolerance is $10^{-4}$.

Using the backward bound for each agent gives the following upper bound on the projected separation margin,
\begin{align*}
 M(s)&=A-Cs+\tfrac12 S(a_i+a_j)s^2,\\
 A&=n^\top(g_j-g_i)-r_{ij}+S(\epsilon_{p,i}+\epsilon_{p,j}),\\
 C&=n^\top(w_j-w_i)-S(\epsilon_{v,i}+\epsilon_{v,j}).
\end{align*}

Substituting the parameters yields $A\approx 2.51379\times10^{-4}$~m and $C\approx0.0565164$~m/s. The bound is positive at $s=0$ and $s=0.25$~s, the last knot and the preceding midpoint. Its minimum occurs at $s=C/[S(a_i+a_j)]\approx 0.0112413$~s. Substitution gives $M(s)\approx-6.628\times10^{-5}$~m. Even with both terminal tolerances, the pair cannot maintain the projected clearance. The sign follows from the full rational inputs, before rounding the displayed values.

\section{Seven-Quadrotor Example}
\label{app:plant}
Use SI units. The initial horizontal reference offsets of the five incumbents are $(1,\sqrt3),(2,0),(1,-\sqrt3),(-1,-\sqrt3),(-1,\sqrt3)$. Their altitudes are $(2.2,2.8,2.4,2.9,2.3)$, and their common position and velocity errors are $(-0.2,0,-0.15)$ and $(-0.2,0,0.12)$. The two newcomers have horizontal reference offsets $(-2,0)$ and $(-2,\sqrt3)$ at altitudes $2.65$ and $3.1$. Their world-frame entry states are
\begin{align*}
 (p_6,v_6)&=((-1.8,2,2.2),(3.2,2,0.5)),\\
 (p_7,v_7)&=((1,4.7+\sqrt3,3.45),(2.3,0.8,-0.35)).
\end{align*}
The nominal mass is $1$, arm length $0.17$, yaw torque ratio $0.02$, maximum rotor thrust $5$, motor lag $0.025$ and gravity $9.81$. Diagonals of $J,D_l,D_q,D_\omega$ are respectively $(0.005,0.005,0.009)$, $(0.08,0.08,0.12)$, $(0.015,0.015,0.025)$ and $(0.001,0.001,0.0015)$. Position and velocity gains are $(12,12,36)$ and $(6,6,12)$. Attitude and angular-rate gains before multiplication by inertia are $(900,900,160)$ and $(48,48,22)$. Wind is zero in the nominal run. Otherwise, with $\odot$ denoting componentwise multiplication and $(x,y,z)$ the vehicle position,
\begin{align*}
 V_w&=(0.35,0.15,0.05)+(0.6,0.45,0.2)\odot\sin\phi,\\
 \phi&=(0.7,0.5,0.9)t+(0,0.6,-0.4)\\
 &\quad +(0.11y,0.09z,0.07x).
\end{align*}
The perturbed plant increases mass to $1.1$ and lag to $0.0375$, with controller settings unchanged. The rigid-body integrator uses fourth-order Runge--Kutta with exact exponential motor updates at each substep.

\emph{Planning workloads.} The two baseline replans use $(N,M,K)=(6,15,21),(7,21,19)$, with 2524 and 2713 scalar variables and 1353 and 1473 interval tests. In Table~\ref{tab:quad}, $J_j=\sum_k h_{jk}\sum_{i\text{ active}}\|u_{i,k}\|_2^2$ charges only the executed duration $h_{jk}$ of cell $k$ in stage $j$. It measures reference effort. Baseline times exclude cached initialization and final verification.

\emph{Actuation and step size.} At least one thrust command clipped in $0.44$--$1.03\%$ of active vehicle intervals for minimum peak and none for Energy. Actual thrust stayed below $4.46$~N. Replaying the nominal references at $1$~ms changed the two episode peaks by $7.16\times10^{-5}$ and $1.83\times10^{-5}$~m, respectively. This comparison checks integration step size only.

\emph{Timing.} Across the three plants, median first/second pass times were $32.63/30.76$~s at entry 1 and $27.55/41.07$~s at entry 2. Solver-reported portions were $0.18/0.40$ and $0.43/3.52$~s. Non-solver time includes modeling and canonicalization, which the logs do not separate.

Direct sparse assembly of \eqref{eq:soc} (Clarabel 0.11.1, one thread, AMD EPYC 9V74) on the three minimum-peak histories gave median assembly, primary, effort and replay times of $(73,181,300,11)$ and $(82,195,579,10)$~ms. Each pass includes setup. Column medians need not add to the median total. The $2.72$~s windy case returned reduced accuracy but passed replay within $10^{-6}$. At the nominal second event, allowances $10^{-6}$ and $10^{-5}$~m gave efforts $8.34$ and $6.10$.

\emph{Delayed activation.} At request $e$, evaluate the current plan at $e+0.25$~s and extrapolate the entrant at constant velocity. Active members track the old plan until that switch, when the entrant joins the simulation. Deadlines stay fixed and $P_j$ starts at the request. The delay is prescribed independently of computation. The sampled clearance covers only active vehicles. The simulated switch does not test the actual-state acceptance condition of Section~V-C. Times include assembly, solve and verification. Nominal Energy alone took $146.4$ and $213.4$~ms without delay. EPYC replay reproduced the flight metrics but exceeded the budget.
\end{document}